\documentclass[10pt]{article}

\usepackage[margin=1in]{geometry}
\usepackage[square,numbers,sort&compress]{natbib}
\usepackage[draft]{hyperref}
\usepackage{amsmath,amssymb,bm,mathtools}
\usepackage[T1]{fontenc}
\usepackage{lmodern,microtype}
\usepackage{titlesec}
\usepackage{graphicx}
\usepackage{natbib}

\titleformat{\section}{\normalfont\normalsize\bfseries}{\thesection.}{1em}{}
\titleformat{\subsection}{\normalfont\normalsize\bfseries}{\thesubsection.}{1em}{}
\let\originalbibitemNoStop\bibitemNoStop
\renewcommand{\bibitemNoStop}{\unskip\originalbibitemNoStop}

\begin{document}

\begin{center}
{\normalsize\bfseries
Information Thermodynamics of Brownian Locking\par}
\vspace{0.8em}
{\normalsize Donhee Ham$^{*}$\par}
\vspace{0.3em}
{\small John A. Paulson School of Engineering and Applied Sciences,\\
Harvard University, Cambridge, MA, USA\par}
\vspace{0.3em}
{\small $^{*}$Corresponding author: donhee@seas.harvard.edu\par}
\end{center}

\begin{abstract}
\noindent Inspired by our recent study of the information thermodynamics of phase locking in self-sustained electronic oscillators, we devise a system of two Brownian particles that can be locked to each other---through locking, the originally faster-diffusing particle inherits the slow diffusion of the other---as a geometric-mechanical platform for exploring information thermodynamics. We show that establishing Brownian locking reduces the system entropy through the acquisition of mutual information between the two particles. The heat released during quasistatic locking, calculated directly from the mechanical energetics of locking, precisely accounts for the acquired mutual information, thus demonstrating the attainment of the Landauer limit. Maintaining the acquired information requires no further net environmental entropy production. A further finding is that identical Landauer-limit expressions in the Brownian-particle pair and the oscillator pair admit different informational interpretations owing to the different physical nature of the variables being locked.
\end{abstract}

\noindent In a recent paper \cite{HamTimekeeping}, we explored the thermodynamic structure underlying the generation and transfer of temporal coherence in self-sustained electronic oscillator systems. The phases of these oscillators undergo diffusion driven by thermal noise, limiting their timekeeping precision \cite{Lax,Ham2003}. In examining the transfer of temporal coherence in Ref. \cite{HamTimekeeping}, we considered two oscillators with different phase diffusion constants---i.e., different levels of timekeeping precision---and established phase alignment between them so that the originally faster-diffusing oscillator inherits the phase diffusion of the slower-diffusing oscillator in place of its own fast phase diffusion, thereby improving its timekeeping precision. There we showed that establishing phase locking entails the acquisition of mutual information between the two oscillator phases, and that, in the reversible limit, the mutual information so acquired exactly accounts for the environmental entropy produced in the locking process, thus demonstrating the attainment of the Landauer limit in phase locking.

The Landauer limit \cite{LandauerIBM, Parrondo} has long been explored in the context of information erasure \cite{SagawaUeda2009,Zulkowski2014,Berut2012,Jun2014}. Also, the thermodynamic cost of acquiring mutual information has been studied in quantum and biochemical systems \cite{Huber2015,Bruschi2015,Ouldridge2017}, and the utilization of acquired mutual information has been explored for work extraction and refrigeration \cite{SagawaUeda2012,Sagawa,HorowitzEsposito2014,Koski2015,Paneru2018}. Ref. \cite{HamTimekeeping} differs in that mutual information is acquired through phase locking between two dynamical systems, is utilized to slow the loss of timing information, and can contain both continuous and discrete components owing to the topological ambiguity in phase.

Having identified phase locking between two electronic oscillators as a mechanism for acquiring mutual information at the Landauer limit \cite{HamTimekeeping}, in the present paper we construct a geometric-mechanical analogue of this mechanism.
It is a system of two Brownian particles with different diffusion constants, in which the faster-diffusing particle can be locked to the slower-diffusing particle to inherit its slow diffusion. We show that, as in electronic phase locking, establishing Brownian locking entails the acquisition of mutual information between the two particles and that the heat released during quasistatic locking precisely accounts for the acquired mutual information in the Landauer limit. Interestingly, a distinction emerges between electronic phase locking and mechanical Brownian locking despite their mathematical correspondence: while the topological ambiguity associated with the phase variables allows for both discrete and continuous components of mutual information in electronic phase locking, the geometric relation between the spatial position variables in Brownian locking gives rise to entirely continuous mutual information. That is, identical mathematical expressions for information acquisition and its thermodynamic cost in the Landauer limit can have different informational interpretations depending on the physical nature of the variables being locked. \\

\begin{figure}[t]
 \centering
 \includegraphics[width=0.5\textwidth]{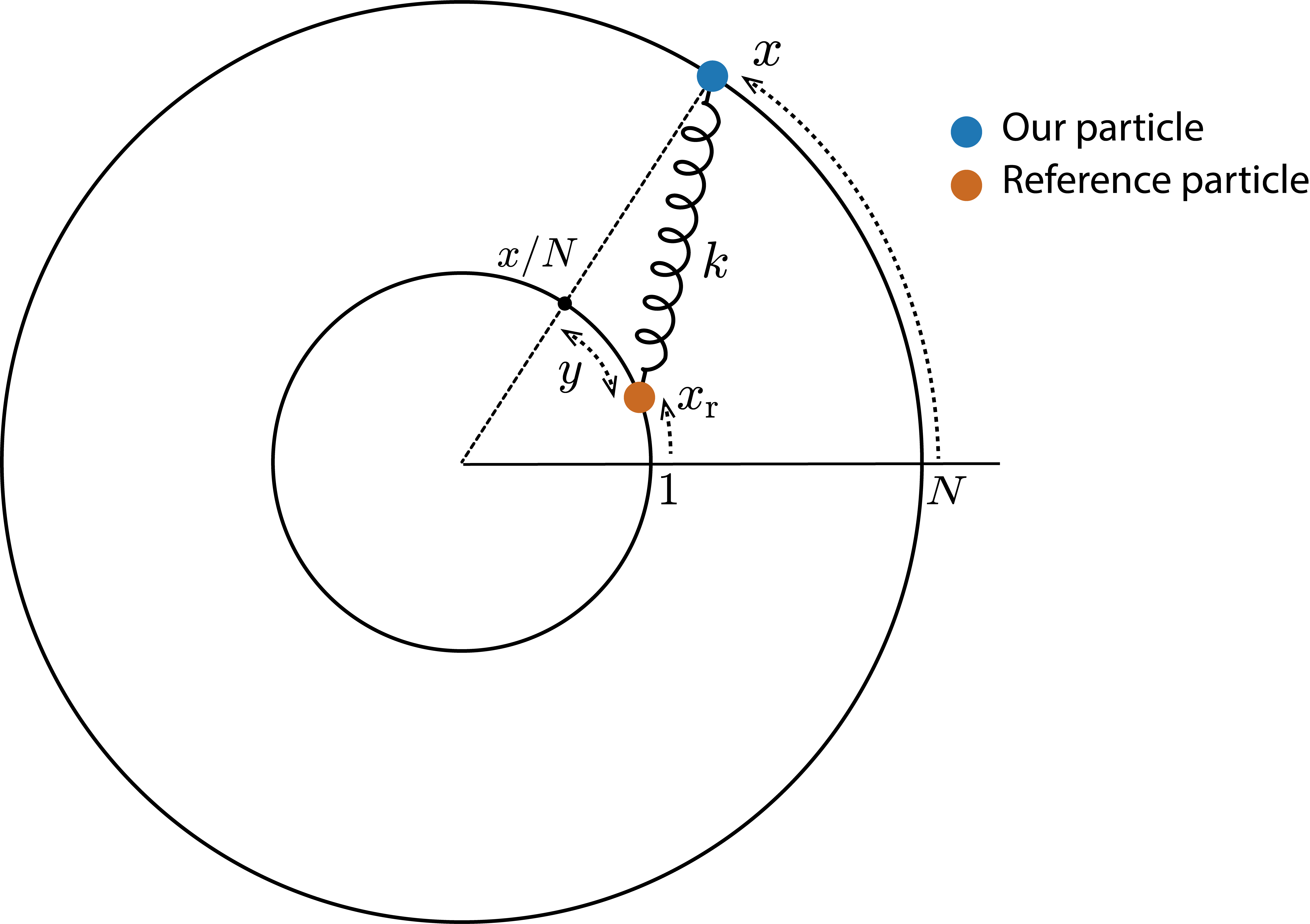}
 \caption{\small Schematic illustration of the Brownian locking system, shown for $N>1$. The two Brownian particles are confined to concentric circular tracks of radii $1$ and $N$ and coupled by an ideal harmonic spring of zero rest length.}
 \label{fig:springviolinsonata}
\end{figure}

\noindent\textit{\bf Brownian locking}---Consider two Brownian particles confined to two concentric circular tracks of radii $1$ and $N$, where $N$ is a positive real number (Fig. \ref{fig:springviolinsonata}). We denote their positions along the tracks by $x_\mathrm{r}$ and $x$, defined modulo $2\pi$ and $2\pi N$, respectively. Both particles are in contact with thermal baths at temperature $T$. In the absence of coupling, their diffusion dynamics are described by the following Langevin equations in It\^o form:
\begin{equation}
 dx_\mathrm{r}=\sqrt{2D_\mathrm{r}}\,dW_\mathrm{r},\qquad
 dx=\sqrt{2D}\,dW,
 \label{eq:free}
\end{equation}
where $D_\mathrm{r}$ and $D$ are the diffusion constants for motion along the tracks, corresponding to angular diffusion constants $D_\mathrm{r}$ and $D/N^2$, respectively, and $W_\mathrm{r}$ and $W$ are independent Wiener processes. $D_\mathrm{r}$ is assumed to be much smaller than $D$, sufficiently so that $D_\mathrm{r}\ll D/N^2$. Hence, the particle on the track of radius $1$ undergoes much slower angular diffusion than the other particle. We thus take the former as the `reference particle', with the subscript $\mathrm{r}$ denoting the reference, and refer to the latter as `our particle'. Note that our particle is on the outer track for $N>1$ and on the inner track for $N<1$. We seek to lock our particle to the reference, in the sense that our particle becomes angularly aligned with the reference and follows its much slower angular diffusion. To achieve this locking, we couple the two particles with an ideal harmonic spring of zero rest length and spring constant $k$. We will later show that establishing angular alignment leads to the acquisition of mutual information between the two particles and explore the information thermodynamics of this process. (Of note, the energetics of synchronization between two driven, thermally fluctuating particles coupled to each other on spatially separated circular tracks was studied in Ref.~\cite{Izumida}; our study differs in the geometry of the tracks, the absence of driving, and, most importantly, its focus on information thermodynamics rather than steady-state energy dissipation.)

We can express the position of our particle on the spatial scale of the reference track and define its relative displacement from the reference as $y=x/N-x_\mathrm{r}$, defined modulo $2\pi$ on the interval $-\pi\leq y<\pi$ (Fig. \ref{fig:springviolinsonata}). The potential energy of the spring, $(1/2)k[1+N^2-2N\cos(x/N-x_\mathrm{r})]$, is then a function of $y$ alone. After dropping the constant terms, we obtain
\begin{equation}
 U(y)=-kN\cos y.
 \label{eq:potential}
\end{equation}
With the spring coupling, the two particles no longer obey the independent stochastic differential equations in Eq.~(\ref{eq:free}). Their coupled dynamics yield the following Langevin equation for $y$:
\begin{equation}
 dy=-K\sin y\,dt+\sqrt{\frac{2D}{N^2}}\,dW,
 \label{Eroica}
\end{equation}
where the restoring term $-K\sin y$ follows from the spring potential via $-K\sin y=-[D/(N^2k_\mathrm{B}T)]\partial U/\partial y$, with the locking strength $K=k D/(Nk_\mathrm{B}T)$. In deriving Eq. (\ref{Eroica}), we have used the Einstein relation and neglected the terms involving $D_\mathrm{r}$, given $D_\mathrm{r}\ll D/N^2$. In Eq.~(\ref{Eroica}), the restoring term drives $y$ toward zero, where $U(y)$ has its minimum. The spring thus locks the two particles into angular alignment, or localizes $y$ around zero.

The steady-state probability distribution of $y$, once locking is established, is the von Mises distribution
\begin{equation}
 p(y)=\frac{e^{a_N\cos y}}{2\pi I_0(a_N)}
 \qquad
 \left(a_N\equiv N^2a,\quad a\equiv\frac{K}{D}\right),
 \label{Beethoven}
\end{equation}
where $I_0$ is the modified Bessel function of the first kind of order zero. We have obtained this distribution by solving the corresponding Fokker--Planck equation with periodic boundary conditions. This is also the exact Boltzmann distribution for the potential in Eq.~(\ref{eq:potential}). In the strong-locking regime ($a_N \gg1$), $p(y)$ is sharply localized around zero, with $\sqrt{\langle y^2\rangle} \simeq 1/\sqrt{a_N}$. Thus, $x/N$ closely follows $x_\mathrm{r}$ and the two particles remain angularly aligned in the strong-locking regime. It can be readily shown from the coupled Langevin equations for $x$ and $x_\mathrm{r}$ (not shown) that, neglecting rare relative slips, the two locked particles undergo angular diffusion with a common diffusion constant $DD_\mathrm{r}/(D+N^2D_\mathrm{r})\simeq D_\mathrm{r}$. Locking thus leaves the angular diffusion constant of the reference nearly unchanged while reducing that of our particle from $D/N^2$ to $D_\mathrm{r}$. In sum, after locking, the two particles remain angularly aligned while undergoing the same slow angular diffusion at $D_\mathrm{r}$. \\

\noindent\textit{\bf Information thermodynamics in the Landauer limit}---Here we employ the methods of stochastic thermodynamics developed by Sekimoto, Hatano, Sasa, Seifert, and others \cite{Sekimoto,HatanoSasa,Seifert0,Seifert}, particularly its systematic accounting of system entropy and environmental entropy production. We denote the entropy of the two-particle system by $S_1$ and that of its environment by $S_2$. $S_1$ is the joint entropy of the two particle positions and is given by the Shannon--Gibbs expression
\begin{equation}
 S_1=-k_\mathrm{B}\int_0^{2\pi N}\!dx\int_0^{2\pi}\!dx_\mathrm{r}\,
 p(x,x_\mathrm{r})\ln p(x,x_\mathrm{r}),
 \label{eq:systementropy}
\end{equation}
where $p(x,x_\mathrm{r})$ is the joint probability distribution. We also consider the entropies associated with individual variables of the system, $x$, $x_\mathrm{r}$, and $y$, denoted by $S_1(x)$, $S_1(x_\mathrm{r})$, and $S_1(y)$, respectively. These are calculated also from the Shannon--Gibbs expression using the respective probability distributions $p(x)$, $p(x_\mathrm{r})$, and $p(y)$. 

We seek to compute the change in the system entropy $S_1$ from the unlocked to the locked steady state, and to this end, we follow the same information-theoretic approach as in our analysis of oscillator phase locking \cite{HamTimekeeping}. We first let the two particles reach their steady state while unlocked. Without locking, $x$ and $x_\mathrm{r}$ diffuse independently with angular diffusion constants $D/N^2$ and $D_\mathrm{r}$, respectively. Hence in the unlocked steady state, their probability distributions are uniform over their respective intervals, and the probability distribution of $y$ is consequently uniform over the $2\pi$ interval. Thus, $S_1(x)=k_\mathrm{B}\ln(2\pi N)$, $S_1(x_\mathrm{r})=k_\mathrm{B}\ln(2\pi)$, and $S_1(y)=k_\mathrm{B}\ln(2\pi)$. 

We then establish locking and let the system reach its locked steady state. We examine how each of the entropies changes from the unlocked to the locked steady state and determine the change in the system entropy $S_1$. Since both $x$ and $x_\mathrm{r}$ still continue to diffuse even under the locking---the angular diffusion constant of the reference is still $D_\mathrm{r}$, while that of our particle has changed from $D/N^2$ to $D_\mathrm{r}$---, their probability distributions again become uniform over their respective intervals. Thus, $S_1(x)$ and $S_1(x_\mathrm{r})$ take the same values as in the unlocked steady state, $k_\mathrm{B}\ln(2\pi N)$ and $k_\mathrm{B}\ln(2\pi)$, respectively, and hence $\Delta S_1(x)=\Delta S_1(x_\mathrm{r})=0$. The situation is different for $y$. Locking localizes the initially uniform probability distribution of $y$ to the von Mises distribution [Eq.~(\ref{Beethoven})], reducing the uncertainty in $y$. This must reduce $S_1(y)$. In fact, we obtain $\Delta S_1(y)=k_\mathrm{B}[\ln I_0(a_N)-a_N I_1(a_N)/I_0(a_N)]<0$, where $I_1$ is the modified Bessel function of the first kind of order one. Importantly, since $p(x,x_\mathrm{r})=p(y)/(2\pi N)$ and hence $S_1=S_1(y)+k_\mathrm{B}\ln(2\pi N)$ whether locked or unlocked, $\Delta S_1=\Delta S_1(y)$. The change in the two-particle system entropy upon locking is therefore
\begin{equation}
 \Delta S_1=k_\mathrm{B}\left[\ln I_0(a_N)-a_N\frac{I_1(a_N)}{I_0(a_N)} \right] < 0.
 \label{Arietta}
\end{equation}
The reduction in the system entropy upon locking means that the two-particle system becomes more ordered. The physical origin of this increased order is the reduced uncertainty in $y$, reflecting a gain in relative-position information between the two particles. In fact, the reduction in the system entropy corresponds precisely to the gain in mutual information between the two particles, $I(x;x_\mathrm{r})=[\Delta S_1(x)+\Delta S_1(x_\mathrm{r})-\Delta S_1]/k_\mathrm{B}=-\Delta S_1/k_\mathrm{B}$. (Of note, mutual information associated with synchronization has also been examined in a discrete-state stochastic oscillator model \cite{Chudak}, but without exploring the Landauer limit, to which we now turn.)

We now calculate the increase in the environmental entropy $S_2$---that is, the environmental entropy production $\Delta S_2$---in establishing angular alignment through the locking. We increase the spring constant $k'$ quasistatically from zero to $k$, or equivalently, the locking strength $K'$ from zero to $K$ and the normalized locking strength $a_N'$ from zero to $a_N$. In this quasistatic process, the probability distribution of $y$ follows Eq.~(\ref{Beethoven}) at all times, with $a_N$ replaced by $a_N'$. We calculate $\Delta S_2$ directly from Sekimoto's trajectory-level formulation of stochastic heat \cite{Sekimoto}. The heat released into the environment along a trajectory is $-\int(\partial U/\partial y)\circ dy$, where $\circ$ denotes the Stratonovich product. Using $U=-k_\mathrm{B}T a_N'\cos y$ [from Eq.~(\ref{eq:potential})] and $\sin y\circ dy=-d(\cos y)$, averaging over trajectories in the quasistatic limit, and dividing the resulting mean heat by $T$, we obtain
\begin{equation}
 \Delta S_2=k_\mathrm{B}\int_0^{a_N}a_N'
 \frac{d}{da_N'}\left[\frac{I_1(a_N')}{I_0(a_N')}\right]da_N'.
\end{equation}
Integration by parts immediately yields
\begin{equation}
 \Delta S_2=k_\mathrm{B}\left[a_N\frac{I_1(a_N)}{I_0(a_N)}-\ln I_0(a_N)\right].
 \label{Appassionata}
\end{equation}
Alternatively, as in our analysis of oscillator phase locking \cite{HamTimekeeping}, Eq.~(\ref{Appassionata}) can be obtained from the first law of thermodynamics by calculating the quasistatic work done on the system $W=\int_0^{a_N}\langle\partial U/\partial a_N'\rangle\,da_N'$ and the change in mean potential energy $\Delta\langle U\rangle$, and using $\Delta S_2=(W-\Delta\langle U\rangle)/T$.

As seen from Eqs.~(\ref{Arietta}) and (\ref{Appassionata}), the environmental entropy production calculated from the physical energetics exactly cancels the information-theoretic entropy reduction: $\Delta S_2=-\Delta S_1$. This is the Landauer cost of acquiring relative-position information, or equivalently, mutual information $I(x;x_\mathrm{r})$ between the two particles, in the reversible limit \cite{Sekimoto,HatanoSasa,Seifert0,Seifert,LandauerIBM,Parrondo,Sagawa}. Once the angular alignment is established, maintaining it, or equivalently, maintaining the acquired mutual information, requires no further net environmental entropy production, as the coupled particles satisfy detailed balance.

To gain a more intuitive understanding of how the mutual information is acquired, we consider the strong-locking regime ($a_N\gg1$), in which Eqs.~(\ref{Arietta}) and (\ref{Appassionata}) yield
\begin{equation}
 -\Delta S_1=\Delta S_2=k_\mathrm{B}I(x;x_\mathrm{r})
 \simeq\frac{k_\mathrm{B}}{2}\ln\frac{2\pi a}{e}
 +k_\mathrm{B}\ln N.
 \label{Moonlight}
\end{equation}
For $N=1$, for which $y=x-x_\mathrm{r}$ and $a_N=a$, only the first term in Eq.~(\ref{Moonlight}) survives. This term accounts for the information about $y$ gained by localizing its pre-lock uniform probability distribution over an interval of length $2\pi$ to the post-lock von Mises distribution in Eq.~(\ref{Beethoven}) with $N=1$, whose standard deviation is $\sim 1/\sqrt{a}$. For $N\neq1$, the post-lock von Mises distribution in Eq.~(\ref{Beethoven}) has a standard deviation of $\sim 1/(N\sqrt{a})$. For $N>1$, this standard deviation is smaller by a factor of $N$ than in the equal-radius case ($N=1$): locking with $N>1$ localizes $y$ more sharply than locking with $N=1$, yielding an additional gain of $\log_2 N$ bits of information about $y$. This accounts for the second term in Eq.~(\ref{Moonlight}) as a positive contribution to $-\Delta S_1$. Conversely, for $N<1$, the standard deviation is larger by a factor of $1/N$ than in the equal-radius case ($N=1$): locking with $N<1$ localizes $y$ less sharply than locking with $N=1$, reducing the information gained about $y$ by $\log_2(1/N)$ bits. This accounts for the second term in Eq.~(\ref{Moonlight}) as a negative contribution to $-\Delta S_1$.

In sum, we have devised a geometric-mechanical system in which locking between two diffusively moving particles establishes an exact correspondence between information acquisition and environmental entropy production in the Landauer limit. Before concluding, we would like to note an interesting distinction between this Brownian locking system and our earlier electronic phase-locking system \cite{HamTimekeeping} that inspired it. Equation~(\ref{Moonlight}) has precisely the same mathematical form as the expression obtained from the phase-locking dynamics of electronic oscillators with frequency ratio $N$ \cite{HamTimekeeping}. When $N$ is an integer greater than one, the first and second terms for electronic phase locking admit distinct interpretations in terms of continuous and discrete information, respectively. This distinction has a topological origin: the common periodicity ($2\pi$) shared by all phase variables in electronic phase locking leads to an $N$-fold ambiguity. In Brownian locking, by contrast, the relation between the spatial position variables is geometric: $x$ and $x_\mathrm{r}$ have periodicities of $2\pi N$ and $2\pi$, respectively, and the geometric rescaling from $x$ to $x/N$ is one-to-one. Hence, even for integer $N>1$, no topological ambiguity arises, and the mutual information acquired through Brownian locking is entirely continuous in nature. What we see here is that identical mathematical expressions for information acquisition and its thermodynamic cost in the Landauer limit can have different informational interpretations depending on the physical nature of the variables being locked.

\enlargethispage{3\baselineskip}
\nocite{apsrev42Control}
\bibliographystyle{apsrev4-2}
\bibliography{references}

\end{document}